\documentclass[journal]{IEEEtran}
\usepackage[T1]{fontenc}
\usepackage[utf8]{inputenc}
\usepackage{microtype}
\usepackage{amsmath}
\usepackage{graphicx}
\usepackage{booktabs,array,tabularx}
\usepackage{xcolor}
\usepackage{tikz}
\usetikzlibrary{arrows.meta,positioning,calc,fit,backgrounds}
\usepackage[backend=biber,style=ieee,sorting=none,doi=false,url=false,isbn=false,eprint=false,maxbibnames=6,minbibnames=1]{biblatex}
\AtEveryBibitem{\clearlist{institution}\clearfield{note}}
\definecolor{radio}{HTML}{245C83}
\definecolor{physical}{HTML}{98652B}
\definecolor{muted}{HTML}{EFF3F6}
\newcommand{\msg}[1]{\textsf{#1}}
\newcolumntype{Y}{>{\raggedright\arraybackslash}X}
\begin{document}
\title{Radio–Haptic Bimodal Protocol for Integrated Robotic Communication Networks}
\author{Peini Yi,~\IEEEmembership{Student Member,~IEEE}, Wenchi Cheng,~\IEEEmembership{Senior Member,~IEEE}
\thanks{Peini Yi, Wenchi Cheng are with State Key Laboratory of Integrated Services Networks, Xidian University, Xian 710071, China (e-mails: pnyi@stu.xidian.edu.cn; wccheng@xidian.edu.cn)}
}

\maketitle
\begin{abstract}
Communication in human--robot communities needs to support both close physical cooperation and coordination across a wireless network. Touch offers a local path for exchanging intent, but connecting it to radio raises the challenge that messages arrive after the physical conditions that justified them have changed. This article presents a radio--haptic bimodal protocol that gives contact cues explicit roles in requesting, confirming, and interrupting joint action. A gateway connects these exchanges to remote teammates and carries their validity limits into radio queueing, retransmission, and execution. A simulated cooperative lift shows that local contact reduces radio transmission time by about 70\% while meeting the same task requirements. Further simulations show shorter remote delivery delays and fewer unwanted starts when withdrawn commands are canceled or interruption messages receive priority. These findings motivate radio protocols that account for whether a command still authorizes action, alongside its delivery deadline. Human interpretation of the cues and implementation in a radio stack remain key steps toward deployment.
\end{abstract}

\begin{IEEEkeywords}
6G radio protocols, direct haptic communication, protocol interworking, robot cooperation, task validity.
\end{IEEEkeywords}

\section{Introduction}
In a multi-human multi-robot community, people and robots share everyday spaces and cooperate on tasks such as delivery, cleaning, and assistance. When they work together physically, nearby partners need to coordinate their movements while other teammates rely on wireless messages. This setting gives concrete form to the 6G vision of connecting people, machines, and intelligent services across physical and digital spaces~\cite{Letaief2019Roadmap,ITU2023IMT2030}.

Recent work links robotic tasks with communication scheduling in multi-protocol environments~\cite{Yi2026TaskAware}. For physical cooperation, communication also needs to account for whether a command still authorizes action when it arrives. If readiness changes while a message is queued or retransmitted, meeting its delivery deadline alone does not establish valid permission. This raises the question of how to convey readiness established through physical contact to remote teammates while preserving its expiry and withdrawal state over radio.

Consider a shared lift in this community. A person H and a robot G carry a beam, while a second robot R prepares a separate receiving bay. Force and motion cues through the beam support local H--G coordination, while radio connects G to R, which does not touch the beam. G therefore links two kinds of cooperation: direct physical interaction with H and wireless coordination with R. The challenge is to preserve the meaning and validity of each interaction as coordination crosses that boundary.

People and human--robot partners already communicate through shared objects~\cite{Jensen2021HapticDyads,Shaw2025CoManipulation}. Immersive communication also studies how to render touch at a distance~\cite{Steinbach2012HapticCommunications}. Our focus is the protocol meaning of contact in a distributed task. Distinguishing a deliberate lift request from ordinary beam motion requires interaction context. The protocol accepts a reply only in the right phase and within a known response window. After readiness is withdrawn, the protocol needs to prevent a queued radio message from triggering remote action on stale intent.

\begin{figure*}[t]
\centering
\input{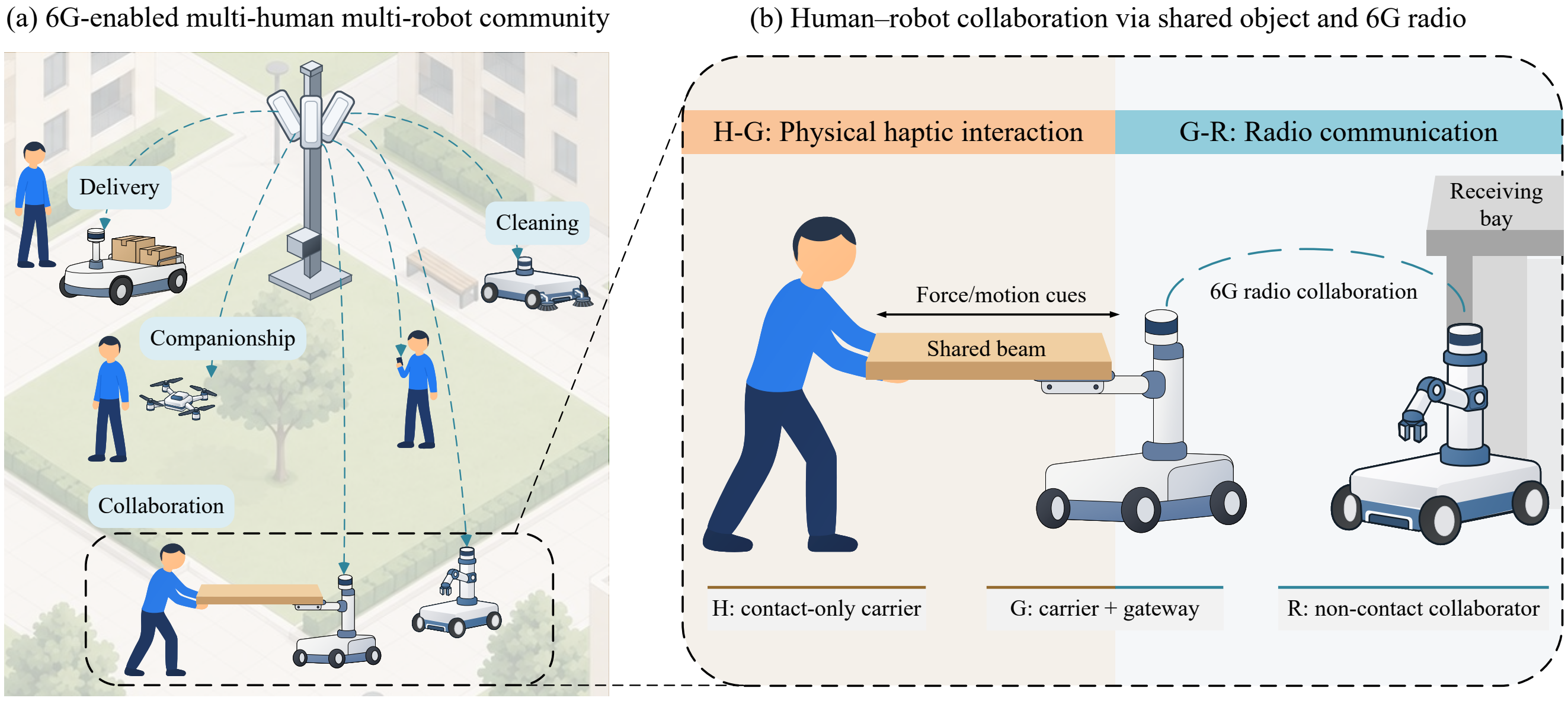}
\caption{Community and H--G--R system. (a) People and robots cooperate with 6G support. (b) H and G coordinate through a shared beam. G also serves as the radio gateway to R, which prepares a separate receiving area.}
\label{fig:community-system}
\end{figure*}

\begin{figure}[t]
\centering
\includegraphics{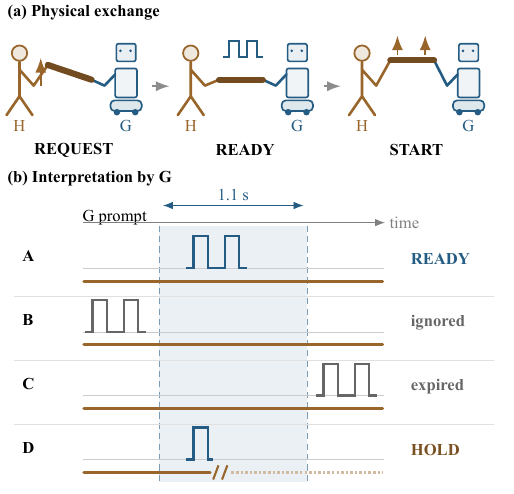}
\caption{Local cues and their interpretation. (a) Preparatory rise, two-pulse reply, and joint lift correspond to REQUEST, READY, and START. (b) Blue shading marks the response window, and brown lines show contact. Identical replies are accepted within the window (A), ignored before the prompt (B), or rejected after expiry (C). Contact loss triggers HOLD (D). Restart requires a fresh exchange. START requires current readiness and maintained contact. Drawings are schematic, and human recognition remains unvalidated.}
\label{fig:local-exchange}
\end{figure}

Motion provides information about intended direction~\cite{Mojtahedi2017Intent}, while human--robot transport offers a precedent for linking perception, intention, and action in a collaborative task~\cite{DominguezVidal2025PIA}. From a communication perspective, feedback applications also depend on whether information remains useful when it arrives, not simply on successful packet delivery~\cite{Zoppi2022Scheduling,Soleymani2022VoI}. These ideas motivate explicit rules for whose turn it is, how long a response remains valid, and how an interrupted attempt ends. Fig.~\ref{fig:community-system} shows the community context and the H--G--R task. Fig.~\ref{fig:local-exchange} introduces the local H--G exchange, which we then extend to R. In the full-task Pure Radio comparison, H also has a wireless interface and all coordination events use radio. In Haptic + Radio, H--G use contact cues and G--R use radio. R and its task remain present in both cases.

Earlier robotic studies compare implicit force information with explicit wireless messages and explore their combined use~\cite{Gildert2018Need,Gildert2019Comparison}. In the H--G--R system, radio carries G's interpretation of the local exchange, not a reconstructed touch sensation. Successful packet delivery does not establish that the reported readiness remains current. The gateway therefore needs to preserve the interaction phase, expiry, and any withdrawal state.

This article proposes a local haptic protocol and a gateway that preserves readiness expiry and withdrawal across queueing and retries. Continuous contact feedback helps H and G coordinate their motion, while the protocol interprets discrete haptic cues to establish readiness and govern the start, interruption, and resumption of joint action. Radio savings come from contact following and local event exchange, while action validity depends on permission rules and gateway checks. The studies assess radio demand and command validity.

\section{Local Haptic Interaction Between H and G}
This section defines the local H--G haptic exchange, specifying how contact cues establish readiness and how acceptance, interruption, and restart rules govern joint action.

\subsection{Contact cues and protocol roles}
Figure~\ref{fig:local-exchange} isolates the mechanism before adding a radio collaborator. H lifts the beam slightly, and G recognizes a candidate \msg{REQUEST}, prompts H, and opens a response window. H answers with two separated force pulses. G counts them as \msg{READY} only while contact is stable and the window is open. A current reply permits \msg{START} for their local joint action. G observes its outcome and provides \msg{RESULT} feedback to close the round. Contact loss instead leads to \msg{HOLD} and local stabilization.

REQUEST, READY, START, RESULT, and HOLD specify five protocol roles rather than five fixed tactile waveforms. Table~\ref{tab:primitives} specifies their local meanings. The synthetic-partner fixture exercised the preparatory rise and two-pulse reply. Reverse prompts, START, HOLD, and outcome feedback use an event-level haptic cue interface. Perceptible waveforms and human decoding remain unvalidated. These component demonstrations do not validate the complete exchange. Detection settings are given in the supplement.

\begin{table*}[t]
\caption{Local protocol roles for H--G. Only the preparatory rise and two-pulse reply have physical cue implementations in the synthetic-partner fixture.}
\label{tab:primitives}
\centering\small
\renewcommand{\arraystretch}{1.18}
\begin{tabularx}{\textwidth}{@{}p{.12\textwidth}p{.42\textwidth}Y@{}}
\toprule
Role & Meaning or cue & Acceptance or recovery rule \\
\midrule
REQUEST & H proposes action with a small rise, and G asks for confirmation. & A detected rise is a candidate request that still requires a reply. \\
READY & H confirms readiness with two force pulses. & Accept only within the response window and under stable contact. \\
START & G signals the start of joint action. & READY is current and contact is maintained. \\
RESULT & G reports the observed action outcome. & Close the round on task outcome, not cue detection alone. \\
HOLD & G signals interruption and stabilizes the beam. & Block new STARTs, recover, and begin a fresh exchange. \\
\bottomrule
\end{tabularx}
\end{table*}

The physical code needs to coexist with the manipulation task. Cue design balances detectability against mechanical disturbance: excessive motion disrupts beam support, while pulses within ordinary load fluctuations are difficult to distinguish from task motion. In this example, a bounded rise proposes the turn and two spaced pulses answer it. Their shape matters, but so does the moment in which they occur: the same reply before G's prompt or after the window closes cannot count as READY. That is why Table~\ref{tab:primitives} pairs each observable cue with a condition for accepting it.

\subsection{Acceptance, interruption, and restart}
The awkward moments reveal why the rules matter. If H says nothing after the prompt, G cannot promote silence to READY. It times out and gives a perceptible reset. If the beam sways in a pattern resembling H's reply, the response window and request context screen out some disturbances. A physically indistinguishable mimic needs a new cue or another observation, not a cleverer timer. And if contact disappears after READY, G enters HOLD, blocks a new START, and stabilizes any motion already underway. Restarting takes a new request and reply. The old round cannot be resumed by a late pulse.

The proposed exchange uses a short state machine at G: idle, waiting for a reply, prepared, moving, then result or hold. Each state narrows what counts next. A second READY in the prepared state is not another vote and cannot restart the timer. Once the beam is moving, lost contact calls for local recovery without waiting for another cue.

G never judges a force pulse alone: it checks the current phase, response window, and contact. H experiences a round through prompt, reply, outcome or hold, and reset. Silence cannot stand for readiness, and a reset must be recognizable before another round begins. These local checks explain how the channel is used. Any system-level benefit must be tested in the complete task below.

\section{Extending the Exchange to H--G--R}
This section extends the local exchange to H--G--R, explaining how G coordinates carrying and receiving and how gateway and receiver checks preserve action permission across radio queueing, retries, and withdrawal.

\subsection{Coordinating carrying and receiving}
\begin{figure*}[t]
\centering
\includegraphics{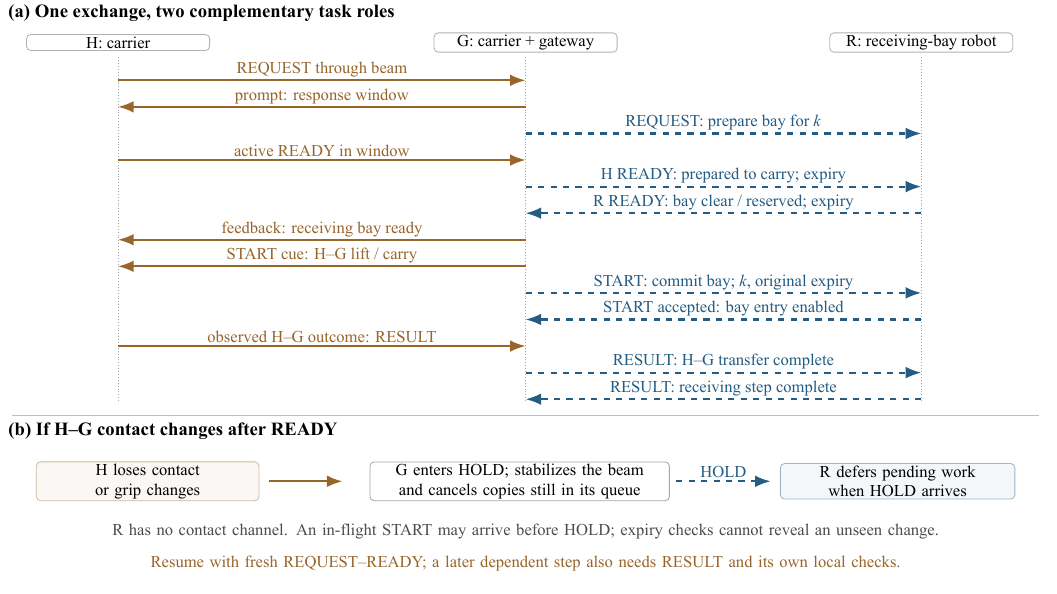}
\caption{H--G--R exchange. H--G carry the beam, while R prepares and commits a receiving bay. H--G events use radio in Pure Radio and contact in Haptic + Radio. Both retain R and identical task obligations. Bay transport is proposed. The study models a vertical lift and timed receiving operation. If START reaches R before HOLD, R has not yet learned of withdrawal.}
\label{fig:exchange}
\end{figure*}

Figure~\ref{fig:exchange} adds R, which prepares a separate receiving bay without touching the beam. G translates H's request and reply into radio events, while R returns the bay's status. H's READY means prepared to carry, while R's READY means the bay is clear and reserved. With both responses current, START releases H--G's joint action and R's receiving phase. G requires R's task-level confirmation before bay entry. Local and remote RESULT events then close the complete task. A link ACK cannot establish either physical outcome.

The return path also matters. G needs to make R's status perceptible to H, distinguishing waiting, bay ready, and hold. The proposed return path uses task-specific cues or observable behavior, with human testing needed to establish whether H distinguishes these states reliably. Radio connects two complementary jobs. It does not extend the beam's mechanical channel to R.

The full-task comparison retains R and the same completion obligations. Changing H--G's communication path tests radio demand. Changing the gateway's validity checks tests whether local withdrawal stops queued work. Haptic-only coordination cannot complete this comparison because R has no contact path.

\subsection{Preserving permission across rounds}
Picture R's READY for one transfer arriving during the next. The word READY alone cannot tell G whether to use it. Each radio event therefore carries an interaction ID, participants, intended action, and phase. H's READY means prepared to carry, while R's means prepared to receive. A late answer cannot join a new REQUEST, and a repeated START cannot commit the bay twice. The digital ID is R's counterpart to the perceptible round boundary for H.

Matching the round is not enough if the answer has aged. H's READY is current only for a while after G observes it, and R's bay reservation has its own limit. START and every retry inherit the earlier expiry, plus any tighter action limit. Retransmission provides another delivery attempt without renewing either partner's readiness. The expiry limits the time at which work is authorized to begin. It is not an instruction to drop a beam or release an occupied bay. Implementations need bounded clock error or a remaining-lifetime calculation that includes time already spent in transit.

Suppose H's answer expires at 300 ms and R's bay reservation at 260 ms. START must arrive before 260 ms. A retry at 270 ms is still too late, however fresh its packet timestamp looks. R must renew its reservation, and H's answer must still be current when the team proceeds. These times illustrate the rule. They are not measurements of bay preparation.

Three clocks serve different purposes. The human response window allows time to perceive and answer a cue. The readiness lifetime limits how long that answer authorizes action. The radio deadline budgets delivery after a message is generated. A short radio deadline does not require a person to respond within that deadline. The later 1-ms study uses a research operating point to expose contention, not a deadline derived from the lift's mechanics.

Loss of contact or bay availability withdraws readiness even before its timer expires. If H loses contact, G stabilizes the beam, blocks further STARTs, clears copies still in a queue it controls, and sends HOLD to R. If the bay becomes unavailable, R sends HOLD back. Before taking its receiving step, R checks the round, expiry, known HOLD state, prior execution, and its own bay conditions. If an in-flight START reaches R before HOLD and before expiry, R still lacks the withdrawal information. Reliable delivery alone does not eliminate this interval of unequal knowledge. Fresh confirmation or a local interlock is needed when an irreversible step requires protection during this interval.

\subsection{Queue checks and radio support}
The experiments implement validity checks in an upper-layer queue and endpoint model. The following placement within the radio stack is proposed, with further detail in the supplement.

Only the application and haptic gateway generate task phase, READY expiry, and withdrawal state from task logic and contact observations. Radio layers do not infer these states. A proposed user-plane interface exposes the interaction ID, message role, original expiry, and known withdrawal flag, linking each queued command to later cancellation updates. In the proposed stack mapping, PDCP uses that association for \emph{queue discard}, removing eligible pending commands when their interaction expires or is withdrawn. RLC applies \emph{retransmission suppression} to eligible obsolete copies, while MAC withholds new transmission opportunities for commands marked invalid, subject to lower-layer consistency rules~\cite{ETSI2025NRMAC}. For \emph{priority handling}, MAC serves a separately identified HOLD message before ordinary queued commands so that the receiver learns of withdrawal sooner. At the robot endpoint, execution still requires a matching round, unexpired permission, no known HOLD, and no prior execution. Checks of contact, load support, and bay availability remain local robot safety responsibilities.

Packet age alone is insufficient. A fresh retransmission of a withdrawn START carries an obsolete command. A delayed RESULT remains useful when recovery depends on the reported outcome. The original expiry and withdrawal state identify invalid action commands. HOLD and useful RESULT messages must remain deliverable.

Cancellation is easiest before a packet leaves a queue. Once data have been numbered, segmented, or placed in a HARQ process, removal needs consistent handling at both ends. The proposed interface does not authorize arbitrary cancellation of an active retransmission process. The proposed mapping assigns capability and timing negotiation to radio resource control and live validity updates to the user-plane interface.

An ACK, an accepted START, and a completed transfer are different milestones. The ACK says bytes arrived. Acceptance says the right round and conditions still hold. RESULT reports what H--G and R actually achieved. Successful delivery of an obsolete START satisfies the link objective but not the action-validity requirement. Keeping those milestones separate tells the team whether a failure came from delivery, interpretation, or the task itself.

\newcommand{\QuotaMainTrials}{144}
\newcommand{\QuotaSensitivityTrials}{51}
\newcommand{\QuotaRadioAir}{9.16}
\newcommand{\QuotaHybridAir}{2.76}
\newcommand{\QuotaRadioPitch}{7.61}
\newcommand{\QuotaHybridPitch}{9.82}
\newcommand{\QuotaSaving}{69.9}
\newcommand{\QuotaSavingLow}{69.0}
\newcommand{\QuotaSavingHigh}{70.9}
\newcommand{\QuotaRadioBudget}{40.0}
\newcommand{\QuotaHybridBudget}{100.0}
\newcommand{\QuotaRadioSparse}{0}
\newcommand{\QuotaHybridSparse}{8}
\newcommand{\QuotaResourceP}{0.0156}
\newcommand{\QuotaCompletionP}{0.0156}
\newcommand{\QuotaBaselineExpired}{3}

\newcommand{\HRRadioTail}{0.556}
\newcommand{\HRHybridTail}{0.437}
\newcommand{\HRRadioOccupancy}{22.20}
\newcommand{\HRHybridOccupancy}{6.53}
\newcommand{\HRRiskReduction}{65.5}
\newcommand{\HRRiskReductionLow}{32.2}
\newcommand{\HRRiskReductionHigh}{85.3}
\newcommand{\HRPriorityReduction}{19.5}
\newcommand{\HRRadioFailures}{1}
\newcommand{\HRHybridFailures}{0}
\newcommand{\HRReferencePackets}{735,204}
\newcommand{\HRBaselineInvalid}{128}
\newcommand{\HRProposedInvalid}{0}
\newcommand{\HRReceiverInvalid}{127}
\newcommand{\HRProtocolSaving}{11.2}
\newcommand{\HRProtocolSavingLow}{11.0}
\newcommand{\HRProtocolSavingHigh}{11.4}

\begin{figure*}[t]
\centering
\includegraphics[width=\textwidth]{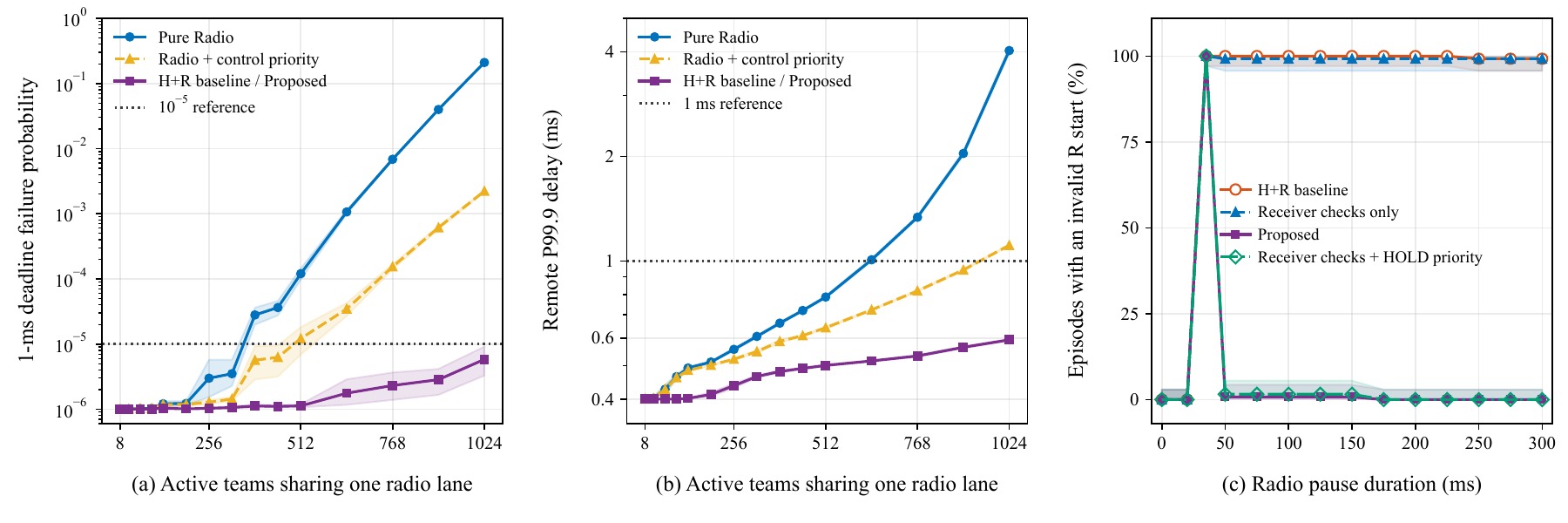}
\caption{Radio delivery and command validity. (a) Model-estimated probability of missing the 1-ms delivery deadline. (b) Mean per-run P99.9 delay among delivered messages. Panels (a) and (b) use 24 paired runs at each of 15 loads, and the two hybrid schemes overlap. (c) Fraction of trials with an invalid R start after H withdraws readiness, using 128 paired runs per pause. Shading shows pointwise 95\% bootstrap intervals in (a) and (b), and Wilson intervals in (c). Zero pause has no withdrawal, and 20 ms ends before withdrawal. All panels assume independent transmission errors and an idealized fast link.}
\label{fig:hrllc-main}
\end{figure*}

\section{Radio Delivery and Command Validity}
The evaluation follows the three panels in Fig.~\ref{fig:hrllc-main}, examining deadline failures, delivery delay, and invalid starts after readiness withdrawal. Detailed settings and supplementary comparisons are provided in the supplement.

\subsection{Shared-task setting}
The lift simulation has H and G raise an 8-kg object by 0.12 m while R prepares a receiving area. Under unrestricted radio service, all schemes complete all eight matched trials within 4.5 s, meeting the same height, tilt, and force limits and obtaining R's confirmation.

Pure Radio sends H--G motion updates over radio. Both Haptic + Radio schemes use contact for local coordination and radio for G--R communication. The ordinary hybrid checks packet age and suppresses duplicates, while Proposed also checks action permission before transmission and execution.

Including all transmission attempts and ACKs, mean radio transmission time per task falls from \QuotaRadioAir{} ms for Pure Radio to \QuotaHybridAir{} ms for Proposed, a reduction of about 70\%. Contact-based local coordination provides the reduced radio workload examined below.

\subsection{Deadline failures and delivery delay}
The radio study examines delivery delay and deadline failures within the broader context of multi-metric quality-of-service (QoS) provisioning for 6G~\cite{Wang2026MultiQoS}. Many teams share one channel, with messages arriving independently and normally served in arrival order. The control-priority Radio scheme serves control messages and ACKs before motion updates. The idealized fast link and 1-ms target represent an IMT-2030 research setting~\cite{ITU2023IMT2030,ITU2026IMT2030Drafts}, rather than a timing requirement of the lift.

Figure~\ref{fig:hrllc-main}(a) shows that deadline failures increase with load for both Radio schemes, while both hybrids remain below the $10^{-5}$ reference throughout the tested range. These probabilities are model estimates under the stated link assumptions. Fig.~\ref{fig:hrllc-main}(b) shows the corresponding delay benefit. At 1024 teams, P99.9 delay is 4.037 ms for Pure Radio, 1.110 ms with control priority, and 0.593 ms for either hybrid. The overlapping hybrid curves show that contact-based local coordination reduces contention for messages to R. The additional permission checks do not change this workload benefit.

\subsection{Invalid starts after readiness withdrawal}
The protocol study pauses radio service just as G queues START. H withdraws readiness 25 ms later and sends a contact HOLD cue that reaches G after a further 20 ms if delivered. The object remains supported throughout this message-level test. Fig.~\ref{fig:hrllc-main}(c) compares the ordinary hybrid, receiver checks alone, Proposed with sender and receiver checks, and receiver checks with HOLD priority.

After a 200-ms pause, invalid starts occur in \HRBaselineInvalid/128 ordinary-hybrid trials and \HRReceiverInvalid/128 receiver-only trials, compared with \HRProposedInvalid/128 for Proposed. G prevents these starts by canceling the queued command after learning of the withdrawal. Giving HOLD priority also produces no invalid starts in these 128 trials by informing R before START arrives. The two mechanisms therefore protect different stages of the exchange.

The peak at 35 ms exposes their shared timing limit: service resumes before the contact HOLD cue reaches G, and all schemes permit an invalid start. The few failures at pauses of 50--150 ms follow lost HOLD notifications. Cancellation and priority handling take effect only after withdrawal information becomes available, and zero observed failures in a finite sample do not establish zero risk.

\section{Open Questions}
\emph{How can a cue be recognizable without disrupting the task?} Signal choice must balance perceptibility, distinction from ordinary motion, and mechanical disturbance across grasps and loads. Human trials should test missed cues, passive mimicry, silence, and recognizable closure after interruption. The synthetic fixture does not establish these perceptual properties, and continuous following also needs calibrated mechanical coupling.

\emph{How should human, machine, and radio deadlines fit together?} Response windows should accommodate participants, readiness lifetimes should reflect physical conditions and reservations, and delivery budgets should leave enough useful time for action. Clock error, retries, and dependencies across larger teams must fit within that budget without renewing stale permission.

\emph{How should protection be distributed when physical state changes faster than messages travel?} Sender cancellation removes known invalid queued work, priority HOLD updates remote knowledge, and receiver checks guard execution. Their joint design must address in-flight commands, segmentation, state recovery, and local interlocks. A physical receiving-bay implementation and a real radio stack are needed to test recovery and cancellation beyond the present models.

\section{Conclusion}
This article proposed a radio–haptic bimodal protocol for integrated robotic communication networks, linking direct physical interaction and wireless communication in multi-human multi-robot environments. By exploiting haptic interactions for local intent exchange and motion coordination while reserving radio resources for remote collaboration, the proposed protocol reduces redundant wireless transmissions and improves communication efficiency. Furthermore, a task-aware gateway integrates haptic and radio signaling through explicit interaction states, validity constraints, and interruption mechanisms. It cancels queued commands after learning that their permission has expired or been withdrawn. Protection against in-flight commands remains limited by the delay in communicating withdrawal. Simulation results demonstrate an approximately 70\% reduction in radio transmission time, improved remote delivery latency, and fewer invalid task executions under communication interruptions. These findings highlight the potential of radio–haptic integration to move beyond conventional packet-centric communication toward task-aware and physically grounded coordination. Future research will focus on experimental validation with human participants, cross-layer protocol implementation, and scalability to larger robotic communities, paving the way for more efficient and responsive human–robot collaboration in 6G and beyond.
\printbibliography[title={References}]

\begin{IEEEbiography}
    {Peini Yi} received the B.S. degree in telecommunication engineering from Xidian University, Xi'an, China, in 2022, where she is currently pursuing the Ph.D. degree in telecommunication engineering. Her research interests focus on B5G/6G wireless networks, robotic communication, reconfigurable intelligent surfaces for wireless networks, and machine learning communication networks.
\end{IEEEbiography}

\begin{IEEEbiography}
    {Wenchi Cheng} is currently a Full Professor with Xidian University. He was a Visiting Scholar with the Department of Electrical and Computer Engineering, Texas A\&M University, College Station, TX, USA, from 2010 to2011. He has published more than 200 international journal and conference papers in IEEE Journal on Selected Areas in Communications, IEEE MAGAZINES, IEEE TRANSACTIONS, IEEE INFOCOM, GLOBECOM, and ICC. His current research interests include 6G wireless networks, electromagnetic-based wireless communications, and emergency wireless communications and systems. He has served or serving as the IEEE GLOBECOM 2026 Tutorial Co-Chair, the Communication Theory Symposium Co-Chair for IEEE ICC 2026, the Wireless Communications Symposium Co-Chair for IEEE ICC2022 and IEEE GLOBECOM 2020,the Publicity Chair for IEEE ICC 2019. He has served or serving as the ComSoc Representative for IEEE Public Safety Technology Initiative, Editor for IEEE Transactions on Wireless Communications. He received IEEE ComSoc Distinguished Lecturer, the IEEE ComSoc Asia-Pacific Outstanding Young Researcher Award, and four IEEE journal/conference best papers.
\end{IEEEbiography}

\end{document}